\documentclass[a4paper, 10pt, twocolumn]{article} 
\usepackage[british]{babel}
\usepackage{microtype}
\usepackage{amsmath,amsfonts,amsthm}
\usepackage[svgnames,table]{xcolor}
\definecolor{GammaDarkGreen}{rgb}{0.113,0.278,0.2745}
\definecolor{GammaCharcoal}{rgb}{0.0706, 0.0706, 0.0706}
\definecolor{GammaRed}{HTML}{B71325}
\definecolor{GammaGreen}{HTML}{004846}
\usepackage{booktabs}
\usepackage{lastpage}
\usepackage{graphicx}
\usepackage{enumitem}
\setlist{leftmargin=*,itemsep=0.4ex,parsep=0ex,topsep=0.8ex,partopsep=0ex}
\setlist[itemize]{label=\color{GammaRed}$\triangleright$}
\usepackage{sectsty}
\chapterfont{\normalfont\Large\color{GammaRed}}
\sectionfont{\normalfont\Large\color{GammaRed}}
\subsectionfont{\normalfont\large\color{GammaCharcoal}}
\subsubsectionfont{\normalfont\normalsize\color{GammaGreen}}

\usepackage{subfig}

\usepackage{caption}
\usepackage{xstring}
\DeclareCaptionLabelFormat{abbrevfig}{\color{GammaRed}Fig.\ #2}
\DeclareCaptionLabelFormat{abbrevtab}{\color{GammaRed}Tab.\ #2}
\usepackage[pdftex]{hyperref}
\pdftrailerid{}
\hypersetup{colorlinks=true,linkcolor=GammaDarkGreen,citecolor=GammaDarkGreen,filecolor=GammaDarkGreen,urlcolor=GammaDarkGreen}

\addto\extrasenglish{%
}

\usepackage{geometry}
\usepackage[utf8]{inputenc}
\usepackage[T1]{fontenc}
\IfFileExists{nimbusmononarrow.sty}{\usepackage{nimbusmononarrow}}{}
\usepackage{tgheros}
\usepackage{sansmath}
\usepackage{fancyhdr}
\usepackage{titling}

\newcommand{\authorstyle}[1]{{\large\color{GammaCharcoal}#1}}
\newcommand{\institution}[1]{{\footnotesize\itshape\color{GammaDarkGreen}#1\/}}
\newcommand{\onbehalf}[1]{{\large\color{GammaCharcoal}#1}}

\pretitle{%
    \noindent
    \begin{minipage}[t]{0.63\textwidth}\vspace{20pt}
        \LARGE\color{GammaRed}
}

\posttitle{%
    \end{minipage}%
    \hfill
    \begin{minipage}[t]{0.33\textwidth}\vspace{-50pt}
        \raggedleft
        \includegraphics[width=\linewidth]{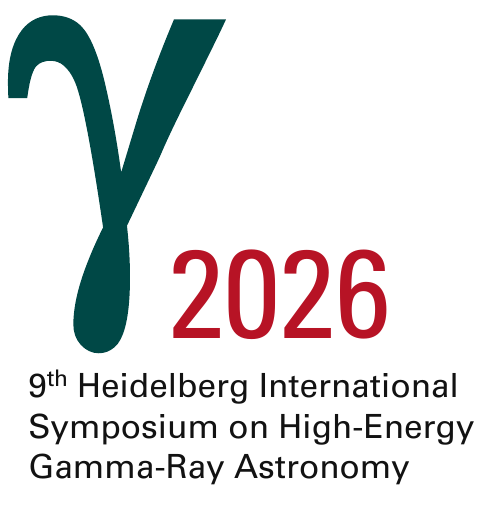}
    \end{minipage}%
}

\preauthor{\color{GammaDarkGreen}}
\postauthor{}
\predate{\begin{flushleft}\large\color{GammaRed}}
\postdate{\par\end{flushleft}}

\usepackage{lettrine}
\usepackage{xstring}
\newcommand{\initial}[1]{\lettrine[lines=2,findent=4pt,nindent=0pt]{\color{GammaRed}\emph{#1}}{}}
\newcommand{\lettrineabstract}[1]{\StrLeft{#1}{1}[\firstletter]\initial{\firstletter}\emph{{\StrGobbleLeft{#1}{1}}}}

\usepackage[backend=bibtex,style=numeric-comp,sorting=none,giveninits=true,citestyle=numeric]{biblatex}
\usepackage[autostyle=true]{csquotes}

\usepackage{lipsum}  
\usepackage{lettrine}
\usepackage{dblfloatfix} 
\newcommand{\pks}{PKS~1510-089~}
\newcommand{\pkss}{PKS~1510-089}
\title{
    Rapid gamma-ray spectral variability during an exceptional flare of \pks
}

\author{ \authorstyle{P.~Pichard\textcolor{GammaDarkGreen}{\textsuperscript{1}}{\textsuperscript{*}}, M.~Cerruti\textcolor{GammaDarkGreen}{\textsuperscript{1}}, F.~Jankowsky\textcolor{GammaDarkGreen}{\textsuperscript{2}}, J.-P.~Lenain\textcolor{GammaDarkGreen}{\textsuperscript{3}}, B.~van Soelen\textcolor{GammaDarkGreen}{\textsuperscript{4}}, A.~Wierzcholska\textcolor{GammaDarkGreen}{\textsuperscript{5}}, M.~Zacharias\textcolor{GammaDarkGreen}{\textsuperscript{2}} \onbehalf{for the H.E.S.S. Collaboration} } \newline\newline {\footnotesize \textsuperscript{\color{GammaDarkGreen}1} \institution{AstroParticule et Cosmologie (APC), Université Paris Cité, CNRS, Paris, France}\\ \textsuperscript{\color{GammaDarkGreen}2} \institution{Landessternwarte Heidelberg (LSW), Universität Heidelberg, Heidelberg, Germany}\\ \textsuperscript{\color{GammaDarkGreen}3} \institution{LPNHE, Sorbonne Université, Université Paris Cité, CNRS/IN2P3, Paris, France}\\ \textsuperscript{\color{GammaDarkGreen}4} \institution{Department of Physics, University of the Free State, Bloemfontein, South Africa}\\ \textsuperscript{\color{GammaDarkGreen}5} \institution{Institute of Nuclear Physics, Polish Academy of Sciences, Kraków, Poland} }\\ \textsuperscript{\color{GammaDarkGreen}*} Speaker}

\date{\today}
\newcommand{\website}{\href{https://plan.events.mpg.de/event/543/}{Proceedings of the 9th Heidelberg Gamma-Ray Symposium}} 

\begin{document}
\sansmath\maketitle
\thispagestyle{fancy}

\lettrineabstract{\pks is one of the few Flat-Spectrum Radio Quasars (FSRQs) detected at very-high energies (VHE; $E > 100$ GeV). During a bright gamma-ray flare in July 2019, the High Energy Stereoscopic System (H.E.S.S.) observed rapid VHE flux variations, with characteristic doubling and halving timescales of approximately 20 minutes. Contemporaneous Fermi-LAT observations provide an opportunity to investigate the spectral evolution of the source across the high-energy (HE; $E > 100$ MeV) and VHE bands. By selecting short temporal intervals and performing joint likelihood fits of Fermi-LAT and H.E.S.S. data, we construct four quasi-simultaneous gamma-ray spectra. The results suggest rapid spectral evolution on timescales of only a few hours. }

\section{Introduction}
Flat-Spectrum Radio Quasars (FSRQs) constitute a rare class of very-high-energy (VHE; $E > 100$\,GeV) gamma-ray emitters, with only 13 sources currently detected by imaging atmospheric Cherenkov telescopes \cite{tevcat}. Among them, at redshift $z = 0.361$, \pks is one of the best-studied objects because of its recurrent episodes of intense gamma-ray activity. Since its first VHE detection with the High Energy Stereoscopic System (H.E.S.S.) in 2009 \cite{HESSdiscovery}, the source has exhibited several major outbursts, notably in 2015 \cite{magic17} and 2016 \cite{HESS2016flare}. In addition to these flaring episodes, persistent VHE emission has been reported by both MAGIC and H.E.S.S. \cite{magic18, HESS2023}. The detection of VHE photons suggests that at least part of the gamma-ray emission is produced beyond the broad-line region.

The shortest variability timescale $t_{var}$ observed from a source directly constrains the characteristic size $R$ of the emitting region through causality arguments,
\begin{equation}\label{eq_caus}
    R \leq c \, t_{\rm var}\,\delta/(1+z)
\end{equation} where $\delta$ is the Doppler factor and $z$ the  redshift of the object.

While the study of the time evolution of the integral flux gives us constraints on the size of the emitting region, the spectral variability provides additional information on the acceleration and radiative processes at work in the jet. When the source variability timescale is short, spectral studies become particularly challenging due both to the intermittent exposure of survey instruments such as Fermi-LAT, which limits the availability of strictly simultaneous HE and VHE observations, and to the low photon statistics available in these short temporal intervals.

In July 2019, \pks underwent an exceptional gamma-ray flare, as announced in an Astronomer's Telegram by the H.E.S.S. Collaboration \cite{atel2019flare}. The event was observed with H.E.S.S. and Fermi-LAT, providing an opportunity to investigate the evolution of the broadband gamma-ray spectrum on timescales of only a few hours. In these proceedings, we focus on the gamma-ray variability of the flare and on the construction of simultaneous and quasi-simultaneous HE to VHE spectra using a joint likelihood analysis. A detailed multiwavelength interpretation and physical modeling of the event will be presented in a forthcoming dedicated publication (H.E.S.S. Collaboration et al., in preparation).

\section{Data analysis}
\subsection{H.E.S.S. analysis}
The source was observed with H.E.S.S. during two consecutive nights, with an exposure of 3.8h on 2019 July 29 (MJD 58693) and 2.6h on 2019 July 30 (MJD 58694). The observations were performed as part of the long-term H.E.S.S. monitoring program of the source. After quality selection, the data were analyzed with the Model Analysis chain \cite{denauroisrolland09} using cuts optimized for low-energy events. All results were cross-checked with an independent calibration and analysis chain \cite{hess06}. Owing to the high flux level reached during the flare, the source was detected with high significance on individual observation runs of 28 minutes duration. The brightness of the event enables a run-wise reconstruction of the VHE light curve, providing sensitivity to variability timescales comparable to the duration of individual H.E.S.S. runs. This approach allows us to investigate the temporal evolution of the flare on sub-hour timescales and to search for rapid flux variations within each observing night. Spectral and temporal products were produced with the Gammapy software \cite{donath_gammapy_2023}. 

\subsection{Fermi-LAT analysis}
Publicly available Pass8 V3 data from Fermi-LAT were retrieved using LAT Data Server \footnote{https://fermi.gsfc.nasa.gov/cgi-bin/ssc/LAT/LATDataQuery.cgi} with the \textit{SOURCE} event class (evclass = 128) and the \textit{FRONT+BACK} event type (evtype = 3). 
Data reduction was achieved using \textit{FermiTools v2.2.0} \footnote{https://github.com/fermi-lat/Fermitools-conda}, provided by the \textit{Fermi Science Support Center}\footnote{https://fermi.gsfc.nasa.gov/ssc/}. A high-level analysis was performed with the Fermipy software \cite{wood_fermipy_2017}.
A binned likelihood analysis was conducted on a region of interest (RoI) with a radius of 10° centered around \pks  for energies between 100 MeV and 500 GeV. All sources of the 4FGL-DR3 catalog \cite{abdollahi_incremental_2022} within  15° of \pks were included in the model. Fermi-LAT data products were also imported into Gammapy in order to allow for a joint analysis with the H.E.S.S. datasets. The LAT-only results obtained within Gammapy were found to be consistent with those derived using Fermipy.

\section{Results}

\subsection{Temporal variability}
\begin{figure*}[!t] 
\centering 
\subfloat[]{ \includegraphics[width=0.6\textwidth]{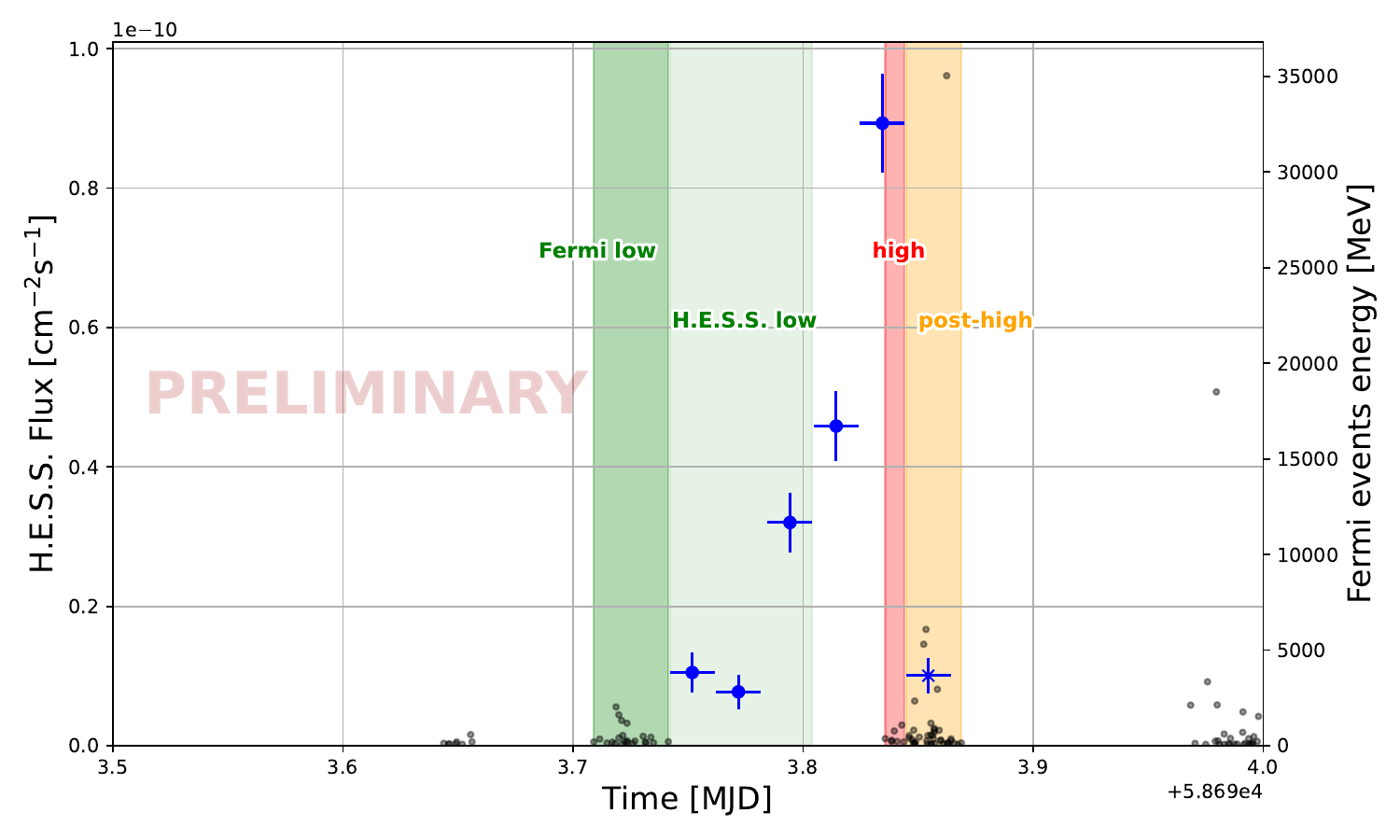}
\label{fig:lightcurve_58693} }
\vspace{-0.3cm}
\subfloat[]{ \includegraphics[width=0.6\textwidth]{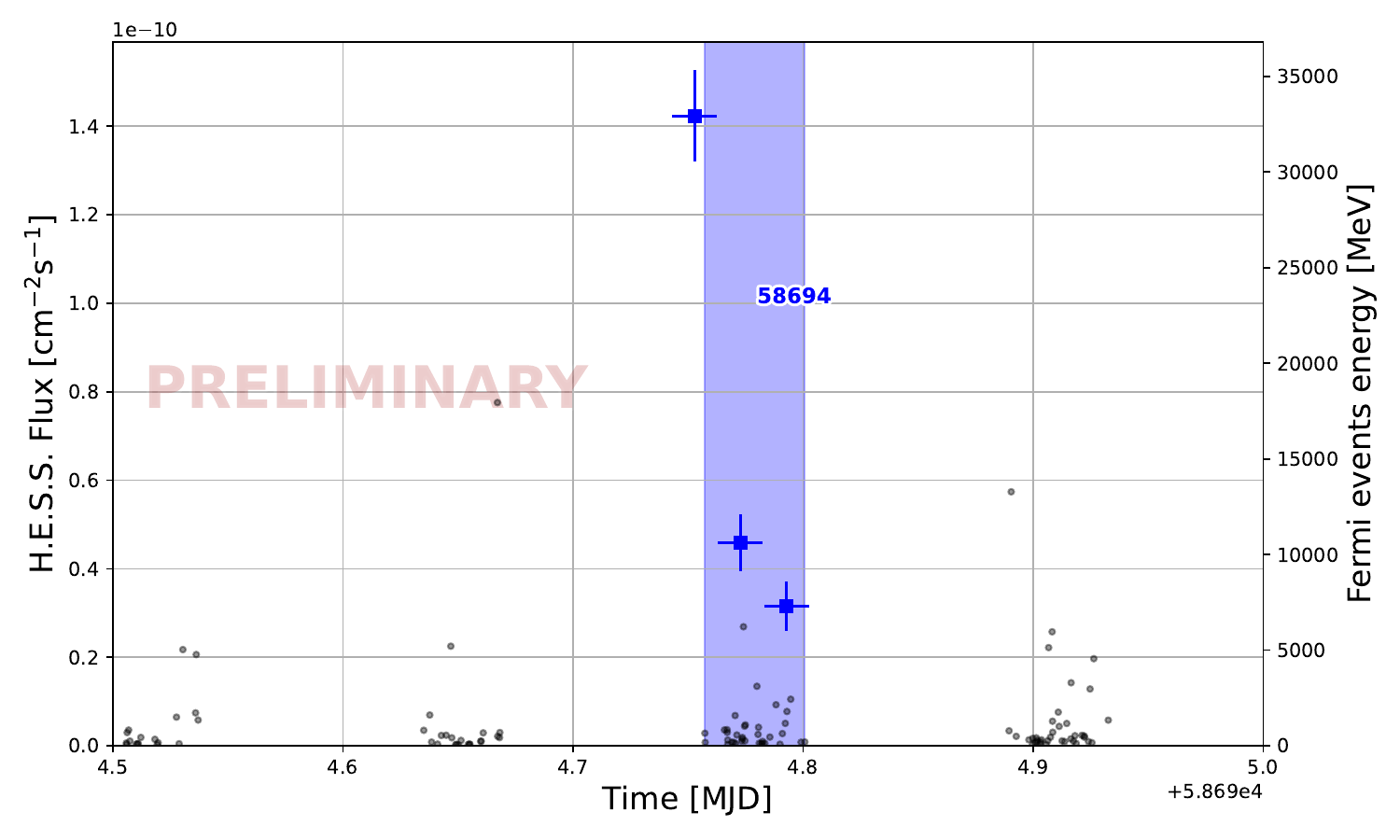}
\label{fig:lightcurve_58694} }
\vspace{-0.3cm}
\subfloat[]{ \includegraphics[width=0.6\textwidth]{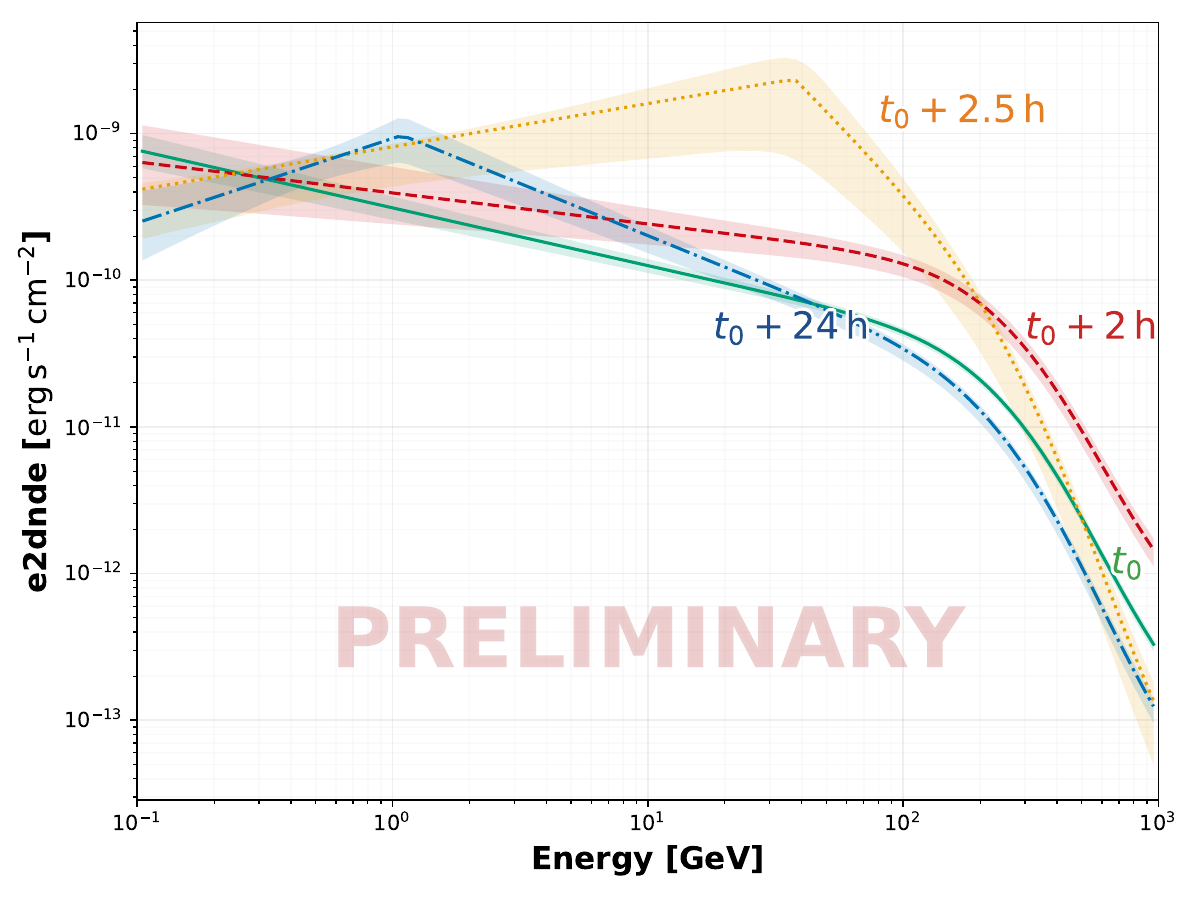} 
\label{fig:he_vhe_sed} } 
\caption{Temporal and spectral evolution of the July 2019 flare of \pkss. Panels (a) and (b) show the run-wise H.E.S.S. light curves during the two observing nights together with the temporal intervals used for the joint H.E.S.S. and Fermi-LAT analysis (low, high, post-high, and second-night states, labeled on the figures). Black markers indicate individual Fermi-LAT photons, while blue markers show H.E.S.S. integral fluxes above the analyses energy thresholds (square, circle and cross markers correspond to thresholds of 136 GeV, 212 GeV, and 295 GeV, respectively). The variation of these thresholds is due to the changing zenith angle of the source during the observations. Panel (c) presents the corresponding joint H.E.S.S. and Fermi-LAT spectral fits and their $1 \sigma$ statistical uncertainty, highlighting the strong gamma-ray spectral variability observed on timescales of only a few hours.} 
\label{fig:combined} 
\end{figure*}

Significant intra-night variability is detected in the H.E.S.S. observations of both nights (Fig.~\ref{fig:lightcurve_58693} and Fig.~\ref{fig:lightcurve_58694}), as confirmed by excess-variance measurements and Bayesian blocks analysis.
The rising phase of the VHE flare observed with H.E.S.S. during MJD 58693 was fitted with the empirical function \begin{equation}
    F(t) = a + \frac{b}{2^{-\frac{t-t_0}{t_{\rm d}}}} 
\end{equation} where $a$ represents a constant baseline flux, $b$ is the normalization of the variable component, $t_0$ is a reference time corresponding approximately to the beginning of the flux rise, and $t_{\rm d}$ is the characteristic flux-doubling timescale.
A characteristic doubling timescale of 19.4 ± 4.8 min is derived. A similarly rapid decay is observed during MJD 58694, yielding a comparable halving timescale of 23.2 ± 3.0 min. These variability timescales measured from \pks are among the fastest ones ever recorded at VHE for an FSRQ (along with PKS 1222+216, see \cite{aleksic_magic_2011}).
The rapid variability suggests a compact gamma-ray production zone with an inferred size of the order of $10^{14}$ to $10^{15}$ cm, even for $\delta = 50$.

\subsection{Selection of temporal intervals}
The minutes-scale variability observed with H.E.S.S. poses a major challenge for the construction of simultaneous HE to VHE spectral energy distributions (SEDs). As Fermi-LAT operates in survey mode, the source is observed only during discrete intervals separated by periods of no exposure (a full cycle takes $\approx$ 3 hours). The characteristic variability timescale of the flare is thus smaller than the LAT observing cadence. In addition, for rapidly evolving events, the use of time-averaged spectra over an entire night may mix physically distinct states of the source and artificially smooth the spectral evolution. To preserve simultaneity while maintaining sufficient photon statistics, dedicated temporal windows were defined around the periods of overlap between Fermi-LAT and H.E.S.S. observations (see Fig. \ref{fig:lightcurve_58693}, \ref{fig:lightcurve_58694}). For each interval, a joint likelihood fit of the Fermi-LAT and H.E.S.S. datasets was performed with Gammapy \cite{donath_gammapy_2023}. Unlike traditional SED-based approaches, this method operates directly at the events level and avoids the intermediate extraction of spectral flux points. This is particularly advantageous in the low-count regime encountered in the shortest Fermi-LAT intervals, allowing us to probe the gamma-ray spectral evolution on timescales of only a few hours.

\subsection{Joint analysis results and spectral variability}

Four temporal intervals were defined in order to investigate the spectral evolution of the flare while preserving the highest possible degree of simultaneity between Fermi-LAT and H.E.S.S. observations (see Fig.~\ref{fig:lightcurve_58693},\ref{fig:lightcurve_58694}). For MJD 58693, three intervals were selected: a low state (green), corresponding to the beginning of the VHE flare and the closest Fermi-LAT exposure window; a high state (red), corresponding to the 12 minute strictly simultaneous interval between the two instruments; and a post-high state (orange), observed shortly after the H.E.S.S. flare peak. Owing to the increasing zenith angle of the source during the night, the post-high interval is characterized by a higher H.E.S.S. energy threshold. For MJD 58694, the overlap between Fermi-LAT and H.E.S.S. observations is more favorable, allowing the definition of a single strictly simultaneous interval (blue). 
The dataset contains one quasi-simultaneous (low-state) and three strictly simultaneous Fermi-LAT and H.E.S.S. snapshots, providing a detailed view of the gamma-ray spectral evolution of a rapidly varying FSRQ flare.

The results from the resulting best fits are visible in Fig.\ref{fig:he_vhe_sed}. Joint likelihood analyses of Fermi-LAT and H.E.S.S. data have rarely been applied to temporal windows as short as those considered here.

Fermi-LAT spectral indices harden from $2.39 \pm 0.26$ during the low period to $1.76 \pm 0.13$ during the post-high period, only 2 hours later. In addition, the broadband spectral shape evolves from spectra adequately described by a simple power law to spectra displaying a significant intrinsic spectral break, even after accounting for EBL absorption. This further supports the presence of rapid gamma-ray spectral variability. Such behavior indicates that the underlying particle population evolves rapidly during the flare.

\section{Conclusion}
We reported on H.E.S.S. and Fermi-LAT observations of the exceptional July 2019 flare of \pkss. 

Run-wise H.E.S.S. measurements reveal smooth flux doubling and halving timescales of approximately 20 min in two consecutive nights, placing the event among the fastest varying VHE flares observed from an FSRQ. 
The joint likelihood analysis of H.E.S.S. and Fermi-LAT data allows the construction of four quasi-simultaneous HE to VHE gamma-ray spectra during the rapidly evolving flare. 
Significant spectral evolution is observed on timescales of only a few hours, which hints at a fast evolution of the corresponding particles within the emission region. A detailed physical interpretation of the flare, including multiwavelength observations and time-dependent modeling, will be presented in a dedicated paper (H.E.S.S. Collaboration et al - in prep.).

\printbibliography[title={References}]

\end{document}